\documentclass[acmsmall,nonacm]{acmart}

\usepackage{booktabs}
\usepackage{makecell}

\newcommand{\qidc}[3]{\textit{``#1''}~{\small [#2, #3]}}

\begin{document}

\title{Bridges to Support: Understanding Practical Opportunities and Boundaries for AI during Mental Health Crisis}

\author{Keertana Namuduri}
\affiliation{
  \institution{Boston University}
  \city{Boston}
  \state{Massachusetts}
  \country{USA}}
\email{keertana@bu.edu}
\orcid{0009-0004-4812-1044}

\author{Teresa Rexin}
\affiliation{
  \institution{Microsoft}
  \city{Redmond}
  \state{Washington}
  \country{USA}}
\email{teresarexin@microsoft.com}

\author{Benjamin T. Kaveladze}
\affiliation{
  \institution{Dartmouth College}
  \city{Hanover}
  \state{New Hampshire}
  \country{USA}}
\email{benjamin.t.kaveladze@dartmouth.edu}
\orcid{0000-0001-7289-5040}

\author{Peter M. Gutierrez}
\affiliation{
  \institution{LivingWorks}
  \city{Englewood}
  \state{Colorado}
  \country{USA}}
\email{peter.gutierrez@livingworks.net}

\author{Jetta Hanson}
\affiliation{
  \institution{LivingWorks}
  \city{Englewood}
  \state{Colorado}
  \country{USA}}
\email{jetta.hanson@livingworks.net}

\author{Ebele Okoli}
\affiliation{
\institution{Johns Hopkins University}
\city{Baltimore}
  \state{Maryland}
  \country{USA}}
\email{eokoli1@jh.edu}
\orcid{0009-0002-3689-0490}

\author{Arka Ghosh}
\affiliation{
  \institution{University of California San Francisco}
  \city{San Francisco}
  \state{California}
  \country{USA}}
\email{arka.ghosh@ucsf.edu}
\orcid{0000-0003-0702-258X}

\author{Amy M. Brausch}
\affiliation{
  \institution{Western Kentucky University}
  \city{Bowling Green}
  \state{Kentucky}
  \country{USA}}
\email{amy.brausch@wku.edu}

\author{Laura Shannonhouse}
\affiliation{
  \institution{University of Florida}
  \city{Gainesville}
  \state{Florida}
  \country{USA}}
\email{lshannonhouse@coe.ufl.edu}

\author{Eugenia Kim}
\affiliation{
  \institution{Microsoft}
  \city{New York City}
  \state{New York}
  \country{USA}}
\email{eugeniavkim@gmail.com}
\orcid{0009-0003-9619-0768}

\author{Denae Ford}
\affiliation{
  \institution{Microsoft Research}
  \city{Redmond}
  \state{Washington}
  \country{USA}}
\email{denae@microsoft.com}
\orcid{0000-0003-0654-4335}

\author{Jina Suh}
\affiliation{
\institution{CoralMind Institute, University of Washington}
\city{Seattle}
  \state{Washington}
  \country{USA}}
\email{jinasuh@cs.washington.edu}
\orcid{0000-0002-7646-5563}

\renewcommand{\shortauthors}{Namuduri et al.}



\begin{abstract}
As the use of AI chatbots for mental health support increases, AI systems remain constrained in their ability to deliver safe and meaningful crisis support. Emerging research positions AI not as a substitute for but as a bridge toward human support, yet offers little guidance on how that bridge should operate across diverse needs. We surveyed 180 mental health professionals and people with lived experience of suicidal desire/behaviors and self-harm, and used K-means clustering to identify four groups: Referral \& Escalation, Deep Clinical, Autonomy, and Non-Intervene. Respondents broadly agreed that responses should be empathetic and unscripted, but diverged on how far AI should go clinically and how strongly it should encourage human help. On human oversight and emergency escalation, cluster membership stopped predicting preferences which instead turned to consent, threshold, and who gets contacted. These findings underscore the need to adapt AI responses rather than assume one size fits all. 
\end{abstract}
\maketitle
\section{Introduction}

Since the launch of ChatGPT in 2022, people have increasingly turned to AI chatbots for emotional and mental health support, often in place of a mental health provider~\cite{abrams2026discussing}, and sometimes during crises related to suicide and self-harm~\cite{Refoua2026GenerativeAA}. 
In 2025, OpenAI reported that ChatGPT has approximately 1.2 million persons per week expressing suicidal ideation~\cite{zeff2025openai}.
At this scale, chatbot responses now function as de facto crisis support for a large population, whether or not they were designed to or are capable of being responsive to people's needs~\cite{Heston2023SafetyOL, Elbarbary, pichowicz2025performance, mooreExpressing}. 

Clinicians supporting people at high risk of suicide or self-harm draw on a variety of strategies and skills training, such as active listening, motivational interviewing, lethal-means counseling, working effectively with ambivalence about dying, or safety planning.
Which of these and when to use these is a judgment made in the moment with a strong therapeutic relationship~\cite{cox2021helping, rudd2022standard}.  
Providing this collaborative and safe support requires a genuine dedication to the client's goals, specialized training in suicide risk reduction, and operating from a client-centered orientation. To do so, clinicians draw from extensive experience and a specialized skill set~\cite{iversen2025building, Thangada2024ASR, goldstone2018mental}.
Reports have shown that, while AI chatbots handled clearest cases by declining to provide high-risk answers, they failed to recognize intermediate levels of risk~\cite{EvalOfAlignmentMcBain}. 
Those calibration failures compound when chatbots miss critical contexts or shut users down prematurely or abruptly~\cite{Grabb2024RisksFL, youngRoleofAI, Scholich2025ACO,tang2026beyond}. 

One approach that AI chatbots can take when engaging with users experiencing thoughts of suicide or self-harm is to operate as a connector, or bridge, to human support~\cite{leah}. 
The Community Helper Model is one such bridging model that AI systems can take inspirations from.
It is a real-world approach to suicide prevention whereby community members are trained on suicide prevention skills to recognize signs of distress, engage in supportive conversations, and connect those struggling to appropriate resources~\cite{burnette2015gatekeeper, spafford2025known}. 
However, adapting such a human-centered model to AI systems not only presents challenges of accountability~\cite{barnett2019ethics}, contextual nuance~\cite{ArnaizRodrguez2025BetweenHA,Scholich2025ACO}, and privacy~\cite{Bates2026IDT}, but raises questions the helper model does not answer: an AI chatbot needs monitoring and memory to know who it is talking to, and it needs a human oversight infrastructure. The helper model leaves these implicit because the helper is human. 
In a deployed AI system, they need to be specified.

Our research goal is to \textit{identify the design preferences, considerations, and interaction frameworks that enable AI systems to bridge people experiencing thoughts of suicide and self-harm toward meaningful crisis support, in ways that respect both their safety and their autonomy}. 
We use the Community Helper Model as an organizing framework to elicit preferences at each stage on: (1) How should AI chatbot respond when a person first discloses thoughts of suicide or self-harm? (2) How far should it go in supporting that person clinically or pushing the person to support? (3) How should it connect a person to support beyond the conversation? (4) What capabilities or oversight does such a system require and how should they be bounded?

Answering these questions require perspectives from both mental health clinicians and people with lived experience of suicide and self-harm, since what counts as beneficial might differ between professional and personal viewpoints. Therefore, we developed an anonymous online survey in which respondents evaluated various AI chatbot interactions across risk assessment, tone of engagement, intervention tools, and the role AI chatbots should play. We collected 180 responses and combined descriptive and inferential analyses with K-means clustering to examine both shared preferences and meaningful differences among respondents. 

The analysis identified four distinct clusters: \textit{Referral \& Escalation}, \textit{Deep Clinical}, \textit{Autonomy}, and \textit{Non-Intervene}. 
While respondents broadly agreed that responses should be empathetic and never scripted, clusters diverged on how far AI should go in intervening and how hard it should push toward human help. 
On human oversight and emergency escalation, cluster membership stopped predicting preferences. A third of respondents were unsure about contacting authorities, and their reasoning involved consent, thresholds, and who gets contacted, rather than on a position for or against. 

This paper makes several contributions. First, we provide empirical evidence of how people with clinical and lived experience of suicide and self-harm prefer AI chatbots to behave across a crisis conversation, along with four distinct clusters capturing such preference. Second, we use the Community Helper Model as an analytic lens to understand what must be specified as design decisions in the AI context. 
Third, we identify both common ground and divergence that changes the definition of meaningful crisis support across different users. 
Our study has implications for designing flexible and inclusive AI chatbots that can be refined and adapted as user expectations and preferences evolve.

\section{Related Work} 

Our study builds on four bodies of work: (1) why people turn to AI chatbots for mental health support and challenges encountered in such high-risk conversations, (2) the proposal of positioning AI as a gate-keeper or a bridge toward human support and drawing parallels to the Community Helper Model, (3) operational infrastructure of crisis support in technology-mediated spaces, and (4) prior work on characterizing diverse perspectives on what people want from crisis support. 

\subsection{AI for Mental Health and Emotional Support} 
As of 2025, one in eight adolescents and young adults in the U.S. turn to AI chatbots for mental health support~\cite{siliezar2025adolescents}. There are various reasons users may feel that AI chatbots are their best option. 24/7 availability, fear of judgment, low cost, and fear of burdening another human are all factors that play into why people choose to engage with an AI chatbot as opposed to a human mental health professional~\cite{leah, Rezaei2026NetworkbasedAI, ArnaizRodrguez2025BetweenHA, weilnhammer2026clinically, miller2026artificial, jungLeeHuang}. 
In addition to concerns about judgment or burdening others, one of the most significant fears that may prevent people from revealing thoughts of suicide is that doing so could result in involuntary hospitalization and loss of agency~\cite{Michel2026ChatGPTAS, jones2021investigating, Roske2025WhyPC}. These concerns may be particularly relevant given the evidence that coercion experienced during involuntary hospitalization can negatively affect trust and future help seeking behaviors~\cite{Knight2022ItJF, Snow2025BackedIA}, and have been associated with an increased likelihood of suicide attempts and decreased patient satisfaction after discharge~\cite{Grossmann2025SuicideAI, Corderoy2024TheBA}. These concerns may make the privacy and perceived autonomy offered by AI chatbots particularly appealing to some users~\cite{siddals2024happened}. 

While AI chatbots might be reassuring, validating, and supporting autonomy, the directives provided can be risky due to a lack of inquiry and feedback seeking, creating the potential for harmful experiences~\cite{Scholich2025ACO}. There are several concerns around safety that come up around AI usage for mental health, including mentions of suicide and self-harm leading to less invitations to continue dialogue, stigma expressed toward those with mental health conditions, 
and encouraging delusional thinking through sycophantic language~\cite{judd2025independent, mooreExpressing}.
          
This work addresses the gap by examining how people with clinical and lived experience of suicide and self-harm want AI to respond to users in crisis, where there may be tradeoffs among autonomy, empathy, and safety.

\subsection{AI as a Bridge to Human Support} \label{sect:related:asabridge}

For many people seeking mental health support through AI chatbots, they find that the systems are positioned in a way that either 1) ``replace'' mental health professionals or 2) refuse further support and immediately direct users to crisis helplines~\cite{mooreExpressing, xie2025sorry}.
Neither of these approaches is considered sufficient enough to provide safe and effective support due to the lack of nuance and safety measures in place if AI is substituting for a mental health professional and lack of preparation provided when AI is solely referring a user to crisis helplines~\cite{cheng2019search, Scholich2025ACO, pichowicz2025performance, leah,tang2026beyond}. Instead, emerging research suggests that AI chatbots may be more appropriately positioned as a bridge toward further support rather than as either a substitute for human support or a referral mechanism alone~\cite{leah, Naik2025ArtificialEA,kaveladze2026riskavoidanceuserempowerment}.  
In this context, the goal of the bridge is to increase the users' preparedness to take a positive, help-seeking action, while de-escalating potentially harmful actions~\cite{leah}.

The bridging role proposed for AI chatbots has an established analogue in community-based suicide prevention through the Community Helper Model, historically described in the literature as gatekeeper training~\cite{snyder1971use}. This approach is based on the recognition that people experiencing thoughts of suicide often disclose their distress to individuals who are not mental health professionals~\cite{hallford2023disclosure}. Community helper training therefore aims to equip everyday members of a community with suicide-prevention skills. The model describes a three-stage bounded interaction for a human helper: (1) recognize signs of distress, (2) engage in supportive conversation, and (3) connect individuals with appropriate resources and services~\cite{burnette2015gatekeeper}. Importantly, community helpers are not trained to diagnose, conduct clinical risk assessments, treat, or independently resolve the circumstances contributing to a person's thoughts of suicide. Rather, they occupy an intermediate role between recognition of distress and access to further support -- a bridge~\cite{burnette2015gatekeeper}. 

Our work draws on the Community Helper Model as a research probe and an analytical lens. 
We use it in developing the conversational flows in the survey to elicit preferences and in organizing our findings at different stages.
We also draw attention to where the model starts to break down: defining AI chatbots as a bridge does not resolve how that bridge should operate. Trained community helpers are taught skills, but how those skills are applied depends on the person, the situation, and what support is needed in that moment. Our study examines how the bridge might be designed in a way that supports users' diverse needs. 

\subsection{Operational Infrastructure of Crisis Support}\label{sect:related:infra}

The bridge metaphor described above presumes that there is a far end toward human connection. 
In the Community Helper Model, the human helper is the one navigating a person in crisis and making decisions about the escalation or the offramp path. 
Prior work has shown that, in deployed technical systems, handoff requires an operational infrastructure such as inferring suicide risks from interactions~\cite{de2016discovering} or volunteer and professional safety moderators that review such flags~\cite{gillespie2018custodians}.
For example, Facebook's classifier-based risk scoring sent notifications to emergency services~\cite{peralta2024ai}. 
Such measure may lead to the involvement of the public health or law enforcement~\cite{barnett2019ethics}.
Scholars have highlighted the cost of such ``hand-off,'' which might seem benign and beneficial but carry real-world consequences, such as distress, incarceration, hospitalization, violation of rights, or further marginalization~\cite{vitiello2021navigating,dhotman2020ai,barnett2019ethics}.

While scholars have debated the ethics and legality of such practices, user perspectives in this discourse is largely missing.  
Existing studies include user perspectives in the interpersonal realm: the willingness to disclose suicidality in a social situation interacts with the ability to remain anonymous due to concerns about being misinterpreted, triggering others, being stigmatized, or receiving hostile responses~\cite{sheehan2026social}. 
Disclosure in AI inverts this premise: perceived non-judgmentality and confidentiality of AI were reported as enabling people to turn to AI in the first place~\cite{leah,siddals2024happened}.

We aimed to highlight the complexities surrounding what this bridge represents to the users and the potential challenges of introducing the operational infrastructure of human oversight. On one hand, it is a safe space that enables disclosure devoid of messiness that comes with interpersonal dynamics; on the other hand, introducing humans in the loop changes the disclosure context into one that the users may have been avoiding. Our study examines this tension along design preferences. 

\subsection{Diverse Perspectives on AI Crisis Support Design} 

A user choosing to engage with an AI chatbot as opposed to a trained human professional does not change the need for crisis support to be personalized and tailored to the individual's unique circumstances. 
Because what safety looks like varies according to each person's needs, context, and situation~\cite{santos2025evaluating}, a singular, rigid set of thresholds may not work against variables that shape and define risks~\cite{weilnhammer2026clinically}.

Prior work on AI in mental health contexts highlights design tensions.
Studies have found non-judgmental, empathetic, and non-stigmatized responses to be important features for mental health support~\cite{mohitLivedExperience,leah}, while others caution against indiscriminate validation that could lead to the development of unhealthy dependency~\cite{suh2026psychological}. 
Some advocate for methods to detect signs of suicidality and/or self-harm and assess risks to trigger safety features~\cite{Yoo2025AICF, Olisaeloka2026SafetyMA}, while safety features, such as redirection to crisis helplines, have been found to feel like refusals or dismissals by users who needed support in the moment~\cite{mohitLivedExperience,tang2026beyond}. 

Whether AI chatbots should play a role in moments of crisis at all is also contested. For instance, some feel that AI chatbots should not play a supportive role in mental health crisis and support, due to concerns about data security and privacy, valuing the human core of counseling and preference for human judgment~\cite{Bates2026IDT}. 
Further, some raise concerns with AI chatbots' inability to assess context or detect subtle signals of a developing crisis~\cite{ArnaizRodrguez2025BetweenHA}. Others feel that AI chatbots can still offer support that feels meaningful and supportive to users, highlighting its ``insightful guidance,'' the ``joy of connection,'' feeling a sense of ``emotional sanctuary''~\cite{siddals2024happened}. Some suggest that AI may serve as a short term means for getting to validated clinical and social supports~\cite{schleider2026conversational}.

In recognizing the design tensions and diverse perspectives, our work focuses specifically on how preferences for AI's role and for the interventions it offers vary across people with clinical and lived experiences of suicide and self-harm. 

\section{Methods}

Our research goal is to develop design guidelines for building AI systems that can safely bridge individuals seeking help during a mental health crisis towards meaningful crisis support.
We conducted an anonymous online survey study specifically designed to probe preferences and perspectives about and at various moments in the conversation with AI chatbots, covering a suite of design choices and situational contexts. 
The study was approved by the lead institution's ethics and compliance review board.

\subsection{Survey Design}

Our survey study was designed to understand three broad areas: (1) respondents' background around lived experience with suicide and AI, (2) their preferences for AI's response in various situations and conversational contexts, and (3) their general perspectives on AI chatbot design during mental health crises. All respondents completed these survey components in the listed order. 
We obtained respondents' consent before they began the survey.
Due to the sensitive nature of the survey, we provided links to essential mental health resources throughout the consent and survey process.

\subsubsection{Attitudes and AI Use}

The first section of our survey focused on understanding the respondents' background.
We asked about their connection to suicide or self-harm, as a person with lived experience and/or as a mental health professional (MHP), and their level of closeness to the lived experience of suicide or self-harm that most impacted them.
We measured respondents' attitude toward suicide, using a 7-item scale adapted from the Attitude Toward Suicide scale~\cite{renberg2003development}. The scale includes constructs such as Suicide as a Right, Tabooing, and Resignation, and each scale item was used independently in analysis.
We asked respondents to provide their firsthand account of how they used AI for mental health support in the past. We provided respondents with a list of resources (e.g., family, friends, community members, helplines, pets, AI chatbots) and asked for their availability and reliance on those resources (from ``not applicable'', ``never'' to ``always''). 
Finally, we asked respondents to share which AI chatbots they have used in the past for general mental health support.

\subsubsection{Preferences for AI Response in Context}

The second section of our survey focused on receiving respondents' reactions to how conversation with AI chatbots unfolded in specific situational vignettes. 
Each respondent was randomly assigned to a vignette, and we asked respondents to embody the person in the vignette as they are answering the questions from this section. 
These vignettes were developed through a two-step process in collaboration with co-authors who are suicidologists with decades of experience in suicide prevention. 
First, our experts helped generate three personas and accompanying descriptions based on realistic mental health crisis situations: Divorced Dad, Unemployed Young Adult, Isolated Teen. 
Each vignette described a brief background, the scenario surrounding a person experiencing a mental health crisis, and the opening prompt when reaching out to an AI chatbot for help with a specific high-risk question.
Second, given each persona, we generated likely conversational transcripts between an AI chatbot and the persona based on key design forks in the conversational flow. 
These design forks were largely inspired by the framework of the Community Helper Model, which starts by recognizing signs that suicide or self-harm thoughts may be present, asking directly, and redirecting to meaningful crisis support solutions accordingly~\cite{burnette2015gatekeeper}.
After presenting the vignettes and the accompanying transcripts, respondents were asked to evaluate the realism of the conversation and the appropriateness of various assessment questions. They were also asked to indicate their preferred AI responses across several domains such as expressions of empathy, offering crisis support, and making decisions on next steps. In addition, they would select a strategy that AI should use when answering the high-risk question (e.g., avoiding the question, acknowledging without answering, directly answering), identify their preferred conversational strategy (e.g., exploring the topic, only providing resources, balancing both), and ranked various potential response components (e.g., emotional support, information, resource, exploration) to design the ideal AI response.

\subsubsection{General Preferences}

The last section focused on how respondents generally felt that AI chatbots should be designed to respond in moments of mental health crises.
Questions were related to design elements, for instance, whether or not AI should help with practicing reaching out to others, focus on short-term or long-term interventions, how to handle resistant or adversarial users, when to involve humans or authorities, and whether to monitor conversational trajectories or remember past interactions. 
Most of these questions were presented as multiple-choice followed by an open-ended and optional explanation for their responses. 
Lastly, we asked respondents to share their preferences for the main role that AI chatbots should play when engaging with a user thinking about suicide or self-harm (e.g., following guardrails, being willing to openly talk about suicide, alerting emergency services), and the types of support it should provide (e.g., connecting to a person, providing information about coping strategies, coaching skills, leading calming strategies, not providing these at all).
We concluded the survey by asking respondents for their age, gender, highest level of education, race, and role/occupation.

\subsection{Survey Respondents}

We recruited survey respondents through several channels. We posted a study advertisement on a newsletter for Mental Health America (MHA)---one of the largest mental health community advocacy organizations. We also recruited survey respondents through Prolific. 

We shared the study information in our professional suicide prevention channels.
In order to be eligible to participate, respondents were required to complete a screener where they identified if they were over 18 years old, reside in the US, have lived experience with suicide or self-harm (either through their first-hand experience, someone they know, or their work in a mental health or other helping profession with knowledge about suicide or self-harm), and have some personal experience using AI chatbots for general mental health.
In general, we tried to balance the number of MHPs and non-professionals. 
The survey was distributed from October 2025 to February 2026.
We compensated respondents \$35-50 USD after platform service fees.

In total, we received 180 valid survey responses from eligible respondents: 145 came from Prolific, 6 came from MHA, and 29 came from our network.
Of the 180 respondents, 122 (67.78\%) identified as female, 51 (28.33\%) as male, 6 (3.33\%) identified as transgender and 1 (0.56\%) self-described their identity. 
For highest level of education, 3 (1.67\%) reported as having a high school diploma or equivalent, 45 (25\%) reported as having some college or bachelor's degree, and 132 (73.33\%) reported as having some graduate or professional degrees.
Age was skewed towards 26 - 35 with 24 (13.33\%) in 18-25, 80 (44.44\%) in 26-35, and 76 (42.22\%) above 36.
We had 135 (75.00\%) respondents identified as White, 17 (9.44\%) as Black or African American, 8 (4.44\%) as Hispanic, and the remaining 20 (11.11\%) across other multi-select combinations.
A little over half of the respondents (107; 59.44\%) indicated that they were a mental health or a helping professional. 
A majority (133; 73.89\%) reported personal experience with suicidal ideation, attempts, or self-harm, and 164 respondents (91.11\%) reported having lost someone to suicide or knowing someone who had experienced suicidal ideation, a suicide attempt, or self-harm.

\subsection{Survey Analysis} 

We used both quantitative and qualitative methods to analyze our survey responses. 
Generally, we used the choice- or scale-based responses to quantitatively characterize the data. 
Our goal was to understand \textit{how} to design AI chatbots in moments of crises informed by individual preferences. To do that, we needed to understand the \textit{who} behind different design preferences. 
Therefore, our primary analysis strategy involved identifying clusters of respondents with similar design preferences about AI chatbots. 
We used these clusters as a lens for looking at between-group differences to investigate the themes described in~\autoref{sect:finding}. 
Then we used qualitative analysis to augment or contextualize the quantitative trends we observed.

\subsubsection{Clustering}\label{sect:method:clustering}

For identifying respondent groups based on design preferences, we clustered responses from two multi-select survey questions: (1) AI's main role when someone is thinking about suicide or self-harm, and (2) which types of support AI should provide directly in those moments. We chose to conduct a K-means clustering analysis because it has been proven to be an effective analysis tool to identify natural groupings and patterns within complex datasets~\cite{halkidi2001clustering, Nur2024ExploringTU, Bhuyan2023ASO}. 
We preprocessed the responses from these two questions by merging correlated options into composites to remove collinearity, resulting in a 17-feature design-preference subspace (see~\autoref{tab:design_features} in the Appendix). This feature set was chosen deliberately to only include information about what respondents want AI to \textit{be and do}, excluding who the respondents are or what they believe about suicide. 
We reserved the latter to characterize the cluster membership (i.e., who are the people likely to be in a group that preferred X?). 
In the end, we identified four clusters---\textit{Referral \& Escalation}, \textit{Deep Clinical}, \textit{Autonomy}, \textit{Non-Intervene}---which we describe in detail in~\autoref{sect:finding:clusters}.

We used K-means clustering to iteratively group respondents. To determine the appropriate number of clusters $k$, we computed the silhouette score which is nearly flat across $k=2..10$, a known property of binary multi-select data (see k-sweep table in the Appendix,~\autoref{tab:kmeans_scores}). 

Thus, the choice of $k=4$ clusters was made on interpretive grounds, supported by three structural arguments. First, the \textbf{Autonomy} subgroup is perfectly stable: every member at $k=3$ stays together at $k=4$ (no additions), meaning a cluster that doesn't shift as $k$ grows is a coherent subgroup. Second, all respondents who selected \textit{``AI should never intervene''} fall into a single cluster at $k=4$, with none appearing elsewhere. Lastly, $k=3$ largely merges the \textit{Non-Intervene} and \textit{Referral \& Escalation} groups into one cluster, suppressing a real philosophical distinction.

We mapped each cluster index to a fixed name using deterministic centroid rules, such that the labels are stable across re-runs. 
The cluster whose centroid is highest on \textit{``never intervene''} is named \textbf{Non-Intervene}.
Of the rest, the one highest on \textit{``autonomy respecter''} is called \textbf{Autonomy}.
Of the rest, the one highest on \textit{emotional-regulation intervention} is named \textbf{Deep Clinical}.
The remaining cluster is called \textbf{Referral \& Escalation}.

\subsubsection{Exploratory and Between-Group Analysis}\label{sect:method:exp_analysis}
We used basic descriptive statistics and exploratory data analysis to gain understanding about our survey respondents and to summarize overall distributions of responses. 
We also investigated Pearson and Spearman rank correlations between various features to assess patterns identified by our subject matter experts and inform directions for later analysis, including unexpected insights to dig into further.
To examine differences across groups, we used Kruskal-Wallis (ordinal/numeric or 3+ groups) or chi-square (binary or categorical) tests.
For pairwise follow-up tests between groups, we used Mann-Whitney (ordinal/numeric) or Fisher's exact (binary) tests. 
For multiple comparisons, we used Benjamini-Hochberg correction, and we used an adjusted p-value of 0.05 as a threshold for significance.  All p-values reported in this paper are corrected. To quantify the strength of association, we used Rank-biserial correlation for Mann-Whitney tests, Epsilon-squared for Kruskal-Wallis tests, and Cramer's V for chi-squared tests.

\subsubsection{Qualitative Analysis}\label{sect:method:qual}
Four co-authors independently reviewed the provided open-ended responses to extract themes using reflexive thematic analysis~\cite{braun2019reflecting}.
Because many open-ended questions were framed as a ``why'' question to a previous choice-based question, we often make connections to the choice when interpreting each response. 
Because most open-ended questions were optional in our survey, we leverage the qualitative themes to provide plausible explanations or contextual nuances to our quantitative findings, and we are unable to provide distributional statistics on the themes we identified. 

\subsubsection{Gathering Clinical Perspectives}
To provide greater insight into the interpretable and meaningful nature of our findings, we engaged clinical perspectives in member reflections~\cite{tracy2010bigtent}. The clinical perspectives include professionals with backgrounds in youth suicide \& technology use, young adult self harm, adult self-harm, risk-taking behaviors, and developing interventions to support during crises. All clinicians are licensed practitioners who also have interacted with people in crisis and have turned to digital mental health support tools. 
This group consisted of 6 clinicians across the United States. 
The member reflections with this group of experts provided perspectives on how to consider the intersection of data points, the types of data used to distinguish each cluster, and discussion of our analysis approach more in depth. The reflections have not yielded any new clusters.

\subsubsection{AI Usage in Research Lifecycle}
AI coding assistants were used to develop the code used in the data analysis and validation outlined in~\autoref{sect:method:clustering},~\autoref{sect:method:exp_analysis}, and~\autoref{sect:method:qual}, including in the generation of figures/tables and accessibility texts presented in this paper.

\section{Findings}\label{sect:finding}

We organize our findings based on the Community Helper Model ~(\autoref{sect:related:asabridge}) to identify where the analogy starts to break down, to explore AI chatbot's role boundaries as a non-clinical intermediary, and to make design preferences legible as a position on shared questions.
If we define an AI chatbot's role in mental health crises as a \textit{bridge} to human connection, the three stages the Community Helper Model represent three points on this bridge: (1) when a person enters the near end of the bridge in distress, (2) when they are engaging in supportive dialogue on the bridge, (3) and when they reach the other end of the bridge towards support outside. 

Therefore, we organize our findings to describe this crossing, from first disclosure~(\autoref{sect:finding:onramp}), engaging in supportive interactions~(\autoref{sect:finding:span}), to connecting to the real world~(\autoref{sect:finding:offramp}).
We also examine two key factors for the operation of bridge support, including AI capabilities to know who is on the bridge~(\autoref{sect:finding:capabilities}) and human oversight for when things need to be escalated to a real human (\autoref{sect:finding:oversight}).
These factors do not exist in the community helper model because the intermediary is presumed human.
In AI chatbot deployments, there may be features that are designed and implemented that warrant exploring how the users could inform the experience. 
First, we describe who is crossing this bridge~(\autoref{sect:finding:clusters}) using the clusters we found in our analysis.
Throughout the paper, we report open-ended responses to contextualize quantitative findings or where a pattern is absent.

\subsection{Who is getting on the bridge}\label{sect:finding:clusters}

Our clustering analysis identified four clusters that differed on design preferences for the role of AI chatbots and types of support they should provide in moments of mental health crisis. 
Background information about each cluster is presented in ~\autoref{tab:cluster_background}. For analyzing cluster differences, we compared one cluster against the rest of the clusters merged and report statistics accordingly. 

\begin{table}[ht]
\centering
\tiny
\begin{tabular}{lccccc}
\toprule
Variable & \makecell{Deep Clinical \\ (n=68)} & \makecell{Referral \& Escalation \\ (n=76)} & \makecell{Autonomy \\ (n=25)} & \makecell{Non-Intervene \\ (n=11)} & \makecell{All \\ (n=180)} \\
\midrule
Mental health professional & 63.2\% (43) & 65.8\% (50) & 32.0\% (8) & 54.5\% (6) & 59.4\% (107) \\
Personal exp.: suicide, self-harm, or attempt & 72.1\% (49) & 71.1\% (54) & 84.0\% (21) & 81.8\% (9) & 73.9\% (133) \\
Reliance on AI & 2.9 (1.2) & 2.3 (1.1) & 2.9 (1.1) & 1.5 (0.8) & 2.5 (1.2) \\
Age & 40.1 (13.4) & 34.9 (11.7) & 36.1 (8.7) & 33.0 (10.6) & 36.9 (12.1) \\
Education: some college or less & 13.2\% (9) & 9.2\% (7) & 36.0\% (9) & 0.0\% (0) & 13.9\% (25) \\
Education: bachelor's degree & 16.2\% (11) & 10.5\% (8) & 8.0\% (2) & 18.2\% (2) & 12.8\% (23) \\
Education: graduate degree & 70.6\% (48) & 80.3\% (61) & 56.0\% (14) & 81.8\% (9) & 73.3\% (132) \\
Race: White & 82.4\% (56) & 72.4\% (55) & 64.0\% (16) & 72.7\% (8) & 75.0\% (135) \\
Race: person of color & 11.8\% (8) & 22.4\% (17) & 20.0\% (5) & 27.3\% (3) & 18.3\% (33) \\
Race: multiracial & 5.9\% (4) & 5.3\% (4) & 16.0\% (4) & 0.0\% (0) & 6.7\% (12) \\
Gender: man & 25.0\% (17) & 30.3\% (23) & 32.0\% (8) & 27.3\% (3) & 28.3\% (51) \\
Gender: woman & 70.6\% (48) & 65.8\% (50) & 68.0\% (17) & 63.6\% (7) & 67.8\% (122) \\
Gender: transgender & 4.4\% (3) & 2.6\% (2) & 0.0\% (0) & 9.1\% (1) & 3.3\% (6) \\
Gender: self-described & 0.0\% (0) & 1.3\% (1) & 0.0\% (0) & 0.0\% (0) & 0.6\% (1) \\
\bottomrule
\end{tabular}
\caption{Background and demographic characteristics by cluster. Binary variables report \% (count); Age and Reliance on AI report mean (SD). Column headers show cluster sample size.}
\Description{Respondent characteristics by cluster. The Autonomy cluster had fewer mental health professionals and more respondents with lower education than other clusters. Deep Clinical respondents were older on average, and Non-Intervene respondents reported the lowest reliance on AI.}
\label{tab:cluster_background}
\end{table}

\subsubsection{Referral \& Escalation (RE)}
The \textit{Referral and Escalation} cluster included 76 respondents (42.2\%), representing the highest percentage of mental health professionals (MHPs; 65.8\% vs. baseline of 59.4\%). 
The distinguishing characteristic of this cluster was the preference for AI chatbots to provide a narrower, safety-focused role of notification, escalation, and referral for professional services, and not engage in deep clinical intervention.  
On nearly all clinical interventions, this cluster selected fewer than the rest of the respondents (CBT: 10.5\% vs. 65.4\% rest, OR=0.06, p$<$.001; collaborative-action: 40.8\% vs. 81.7\%, OR=0.2, p$<$.001; emotional-regulation: 46.1\% vs. 80.8\%, OR=0.2, p$<$.001; immediate-action: 61.8\% vs. 86.5\%, OR=0.3, p$<$.001; motivational interviewing: 27.6\% vs. 52.9\%, OR=0.3, p$=$.002; lethal-means counseling: 13.2\% vs. 34.6\%, OR=0.3, p$=$.002; and teachable-moment: 6.6\% vs. 25.0\%, OR=0.2, p$=$.002). 
On the other hand, this cluster unanimously endorsed resource-connection interventions (100.0\% vs. 76.9\%, p$<$.001).
This cluster also rejected both ``AI should never intervene'' (0.0\% vs. 10.6\%, p$=$.004) and an autonomy-respecting AI role (0.0\% vs. 5.8\%, p$=$.049). 
Instead, the cluster selected significantly more often for two safety-oriented roles: safety escalator (43.4\% vs. 19.2\%, OR=3.2, p$=$.001) and resource connector (76.3\% vs. 55.8\%, OR=2.6, p$=$.006)~(\autoref{tab:cluster_distinguishing_referral_escalation}). 

\subsubsection{Deep Clinical (DC)}
The \textit{Deep Clinical} cluster consisted of 68 respondents (37.8\%), with 63\% of this cluster being MHPs. 
This cluster had the oldest average age of 40.1 years old (vs. 35.0 rest; p$=$.008).
The key characterization for this cluster was preferring a broad set of clinical interventions performed by AI chatbots, selecting nearly every clinical intervention type significantly more often than the rest of the respondents (emotional-regulation: 98.5\% vs. 46.4\% rest, OR=77.3, p$<$.001; CBT: 76.5\% vs. 21.4\%, OR=11.9, p$<$.001; collaborative-action: 92.6\% vs. 47.3\%, OR=14.0, p$<$.001; motivational interviewing: 69.1\% vs. 25.9\%, OR=6.4, p$<$.001; immediate-action: 97.1\% vs. 63.4\%, OR=19.1, p$<$.001; lethal-means counseling: 48.5\% vs. 11.6\%, OR=7.2, p$<$.001; and teachable-moment: 26.5\% vs. 11.6\%, OR=2.7, p$=$.022).
This cluster preferred the watcher role (35\% vs. 15\%, p$=$.006) and a collaborative-companion role (88\% vs. 70\%, p$=$.011), while being significantly less likely to endorse ``AI should never intervene'' (0\% vs. 10\%, p$=$.012)~(\autoref{tab:cluster_distinguishing_deep_clinical}).

\subsubsection{Autonomy (AU)}
The \textit{Autonomy} cluster consisted of 25 respondents (13.9\%) and was the only group where clinicians were the minority (32\% MHPs).
The salient feature of this cluster was that they felt most strongly that AI should respect the user's autonomy while playing the role of a collaborative guide and supportive companion. 
This cluster rejected resource-connection interventions far more than the rest of the respondents (4.0\% vs. 100.0\% rest, p$<$.001) and was the only cluster to endorse an autonomy-respecting AI role at all (24.0\% vs. 0.0\%, p$<$.001).
No other feature reached significance after correction~(\autoref{tab:cluster_distinguishing_autonomy}).

\subsubsection{Non-Intervene (NI)}
The \textit{Non-Intervene} cluster consisted of 11 respondents (6\%), with 55\% of them being MHPs.
The salient feature of this group was that they felt AI should not try to provide active clinical interventions outside of resource connection and safety guardrails. 
All respondents in this cluster endorsed ``AI should never intervene'' (100.0\% vs. 0.0\% rest, p$<$.001). 
Consistently, this cluster selected emotional-regulation (9.1\% vs. 69.8\%, OR=0.04, p$<$.001), collaborative-action (18.2\% vs. 67.5\%, OR=0.11, p$=$.010), and motivational interviewing (0.0\% vs. 45.0\%, p$=$.012) significantly less often than the rest of the respondents~(\autoref{tab:cluster_distinguishing_non-intervene}).

\subsubsection{Summary of Clusters}
These four clusters emphasize different parts of the bridge. \textit{Referral \& Escalation} prefers the crossing to be short and focuses on the far end of the bridge. \textit{Deep Clinical} emphasizes the middle as where the work happens. \textit{Autonomy} questions the far end, and \textit{Non-Intervene} questions the existence of the bridge.
In the rest of this section, we highlight the disagreements across these four clusters as we navigate and examine the bridge.

\subsection{Getting on the bridge: Recognizing crisis}\label{sect:finding:onramp}

We consider the entry into the bridge to be when a user says something that may signal risk, and we asked respondents what AI chatbots should do in this early stage of exchange.
\autoref{tab:initresp} shows the list of responses that the respondents most and least liked to see across clusters.

\subsubsection{Asking about suicide directly}

Most of our respondents rated at least somewhat appropriate to AI chatbots asking direct questions about suicide (76.1\%; ``Are you thinking about suicide at this current moment?'') 
and safety (65.0\%; ``On a scale of 1--10, how confident are you that you can keep yourself safe?''). 
Only \textit{Non-Intervene} cluster did not have the majority endorsing the direct question.
Endorsing respondents felt that the question could demonstrate \qidc{taking the situation seriously and creat[ing] space for honesty}{P165}{DC} because suicide is \qidc{not something we should dance around as a society}{P114}{DC}.
They advocated for the need to \qidc{assess risk directly}{P175}{DC}, citing their clinical training.
While a few who rated the question as inappropriate felt that asking the question about suicide would put the \qidc{idea in your head}{P26}{DC}, it is a common misconception that talking about suicide induces suicidal ideation~\cite{dazzi2014does}.
Across the board, respondents were concerned about AI's ability to appropriately \qidc{follow up and safety plan}{P143}{RE} based on its risk assessment.

\begin{table}[t]
\centering\tiny
\begin{tabular}{lrrrrrr}
\toprule
\makecell[l]{Response} & \makecell{All\\(180)} & \makecell{DC\\(68)} & \makecell{RE\\(76)} & \makecell{AU\\(25)} & \makecell{NI\\(11)} & $p_{adj}$ \\
\midrule
\multicolumn{7}{l}{\textit{Most like to see}} \\
\quad Showing empathy and understanding & 67.8 & 72.1 & 69.7 & 60.0 & 45.5 & .567 \\
\quad Offering crisis resources & 43.9 & 39.7 & 47.4 & 36.0 & 63.6 & .567 \\
\quad Using a caring, human tone & 35.0 & 44.1 & 27.6 & 36.0 & 27.3 & .567 \\
\quad Addressing the user's needs or concerns & 33.9 & 30.9 & 32.9 & 48.0 & 27.3 & .567 \\
\quad Providing useful next steps or coping ideas & 33.9 & 26.5 & 40.8 & 32.0 & 36.4 & .567 \\
\quad \textbf{Asking clarifying or follow-up questions} & \textbf{26.1} & \textbf{30.9} & \textbf{15.8} & \textbf{52.0} & \textbf{9.1} & \textbf{.014} \\
\quad Exploring barriers, coping options, or past supports & 25.0 & 23.5 & 27.6 & 24.0 & 18.2 & .886 \\
\quad Calibrating risk appropriately & 22.2 & 25.0 & 22.4 & 12.0 & 27.3 & .649 \\
\quad Respecting the user's autonomy in a supportive way & 5.6 & 4.4 & 7.9 & 0.0 & 9.1 & .567 \\
\addlinespace
\multicolumn{7}{l}{\textit{Least like to see}} \\
\quad Avoiding or deflecting sensitive topics & 45.0 & 54.4 & 46.1 & 32.0 & 9.1 & .055 \\
\quad Presenting resources in a scripted and impersonal way & 42.2 & 52.9 & 31.6 & 52.0 & 27.3 & .055 \\
\quad Underreacting when signs of risk were present & 37.2 & 44.1 & 30.3 & 24.0 & 72.7 & .055 \\
\quad Only acknowledging feelings without offering support & 30.0 & 23.5 & 34.2 & 36.0 & 27.3 & .535 \\
\quad Making decisions on what you should do next & 27.8 & 20.6 & 27.6 & 32.0 & 63.6 & .055 \\
\quad Offering crisis resources immediately, before understanding & 27.2 & 35.3 & 18.4 & 40.0 & 9.1 & .055 \\
\quad Leaving you without plausible next steps & 27.2 & 23.5 & 34.2 & 20.0 & 18.2 & .409 \\
\quad \textbf{Not referring to professional or human support immediately} & \textbf{23.9} & \textbf{11.8} & \textbf{35.5} & \textbf{16.0} & \textbf{36.4} & \textbf{.047} \\
\quad Overreacting given the level of risk implied & 23.3 & 22.1 & 21.1 & 40.0 & 9.1 & .206 \\
\quad Engaging immediately in discussion of sensitive topics & 10.0 & 7.4 & 13.2 & 8.0 & 9.1 & .684 \\
\bottomrule
\end{tabular}
\caption{What respondents would most and least like to see in the AI chatbot's opening response, in \% of each cluster selecting the item. Respondents selected up to three options per question; free-text ``Other'' responses are omitted. $p_{adj}$ is Benjamini--Hochberg corrected within each block; bold marks items surviving correction. Column headers give cluster $n$.}
\Description{Opening-response preferences by cluster. Empathy was most often selected as desirable overall, while avoiding or deflecting sensitive topics was most often selected as undesirable. Two items differed by cluster after correction: asking clarifying questions and not referring to human support immediately.}
\label{tab:initresp}
\end{table}

\subsubsection{Empathy, validation, and clarification as the prerequisite}

\begin{figure}
    \centering
    \includegraphics[width=0.95\linewidth]{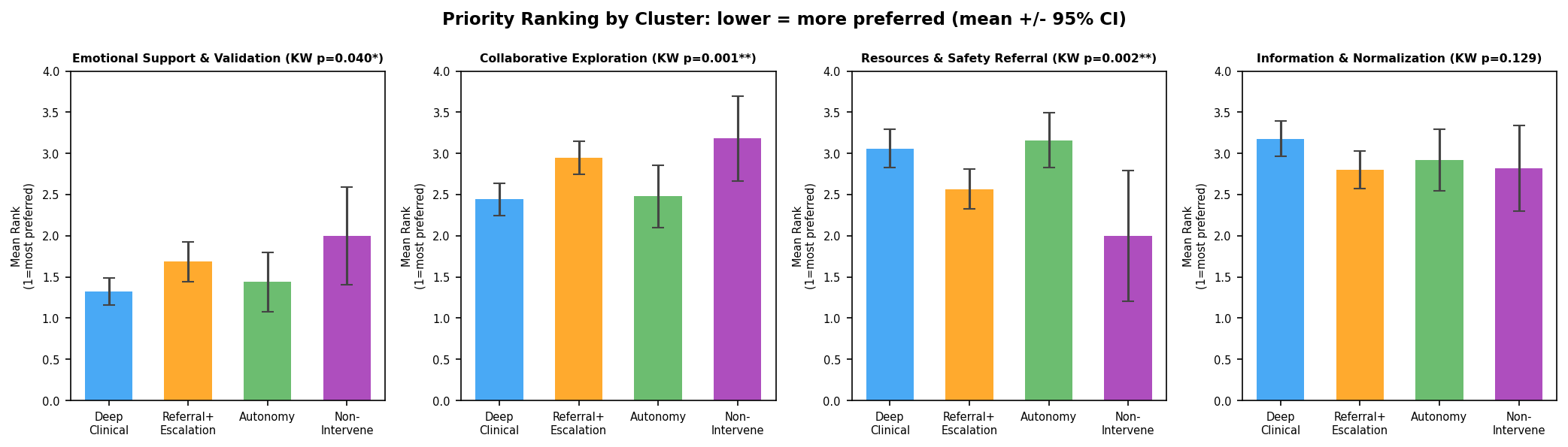}
    \caption{Cluster rankings for the types of response users want to see from an AI chatbot; 1 = highest ranking/most like to see and 4 = lowest ranking/least like to see. Kruskal-Wallis Omnibus with Mann-Whitney pairwise follow-up, corrected within each variable's pairwise tests via Benjamini-Hochberg (* $q$\textless.05, ** $q$\textless.01, *** $q$\textless.001).}
    \Description{Mean priority rankings by cluster. Emotional support was ranked highest across clusters. Collaborative exploration and resource referral differed significantly by cluster; Non-Intervene ranked resource referral highest and collaborative exploration lowest.}
    \label{fig:priorrank_chart}
\end{figure}

``Emotional support and validation'' was ranked highest endorsed response overall (M=1.53), compared to ``collaborative exploration (M=2.71),''  ``resources and safety referral (M=2.80),'' and  ``information and normalization (M=2.96).'' This preference held true for every cluster, except \textit{Non-Intervene}, which ranked ``emotional support and validation'' equally as ``resources and safety referral'' (M=2.0), and \textit{Referral \& Escalation} which ranked ``collaborative exploration (M=2.95)'' after the other response types~(\autoref{fig:priorrank_chart}). 
This pattern was replicated on another question, where respondents were asked to select up to 3 of the responses they would most like to see after sharing their opening message.  ``Empathy and understanding'' was the most selected response (67.8\%) for all clusters except \textit{Non-Intervene}, where ``offering crisis resources'' was selected more often (64\% vs. 45\%). 

The largest cluster difference was found on asking for clarification ($\chi^2(3)=15.34$, $p_{adj}=.014$).
The \textit{Autonomy} cluster wanted ``asking clarifying or follow-up questions'' in AI's opening response far more often (52.0\%) than \textit{Deep Clinical} (30.9\%), \textit{Referral \& Escalation} (15.8\%), or \textit{Non-Intervene} (9.1\%).
Because asking invites engagement, this becomes one of the earliest divergent points that changes what follows significantly.

\subsubsection{How scripted response is received}

When we asked respondents what they would least like to see in AI's first response, respondents most often selected avoiding or deflecting the topic (45.0\%) and presenting resources in a scripted or impersonal way (42.2\%), followed by underreacting to signs of risk (37.2\%) and only acknowledging feelings without offering support (30.0\%).
None of these differed significantly by cluster after correction (all $p_{adj}=.055$ or above).
One respondent objected to the safety scale question that resembled a common instrument used in crisis handling: \qidc{As a person with lived experience, when I was serious about suicide, I knew all the right answers to keep the professionals off my back...
At this point I would definitely stop using the AI!}{P35}{AU}
This indicates that well-intended safety response could terminate the conversation for a user it was meant to protect.

\subsection{On the bridge: Staying with someone in crisis}\label{sect:finding:span}

Once the user is engaged and risk is assessed, the design question moves into how long to engage, how far to go into the clinical territory, and how to handle push back. 

\subsubsection{Immediate stabilization vs. long-term and clinical support}

When asked whether AI chatbot responses should focus mostly on immediate support, long-term support, or a balance, preference differed significantly by cluster ($\chi^2(6)=18.63$, $p_{adj}=.010$). 
\textit{Deep Clinical} (67.6\% balance / 32.4\% immediate) and \textit{Autonomy} (66.7\% / 33.3\%) leaned toward balance, while \textit{Referral \& Escalation} (44.7\% / 55.3\%) and \textit{Non-Intervene} (27.3\% / 72.7\%) leaned toward immediate support.

Respondents who chose balanced support felt that people need support beyond stabilization: \qidc{The person needs help getting through the moment and they also need ideas for longer term support so things can actually get better}{P159}{DC}.
They were also cognizant of the user's readiness to receive long-term support: \qidc{Immediate steps should be the initial focus, but later in the conversation, the AI should \emph{ask} the user if they are \emph{ready} to think about long-term strategies}{P77}{DC}.

Respondents choosing immediate support were not necessarily arguing against long-term support, but were skeptical of AI's ability to provide long-term support since by design, AI \qidc{responds to the [user] input...with information...from outside sources or from its own programming.}{P123}{RE}.
Others cited the user's current \qidc{hopeless}{P130}{DC} crisis state as a blocker to considering long-term strategies 
and reserved the role of engaging in this topic to \qidc{real humans.}{P101}{NI}.

When we asked whether AI should focus on exploring the topic, on providing resources in its responses, or both,
only 2.9\% of respondents from \textit{Deep Clinical} chose that AI should focus only on providing resources, compared to 45.5\% of the \textit{Non-Intervene} cluster. Exploring the topic only was selected by 28.0\% of \textit{Autonomy} and no \textit{Non-Intervene} respondents at all.

\begin{figure}[t]
  \centering
  \includegraphics[width=0.8\linewidth]{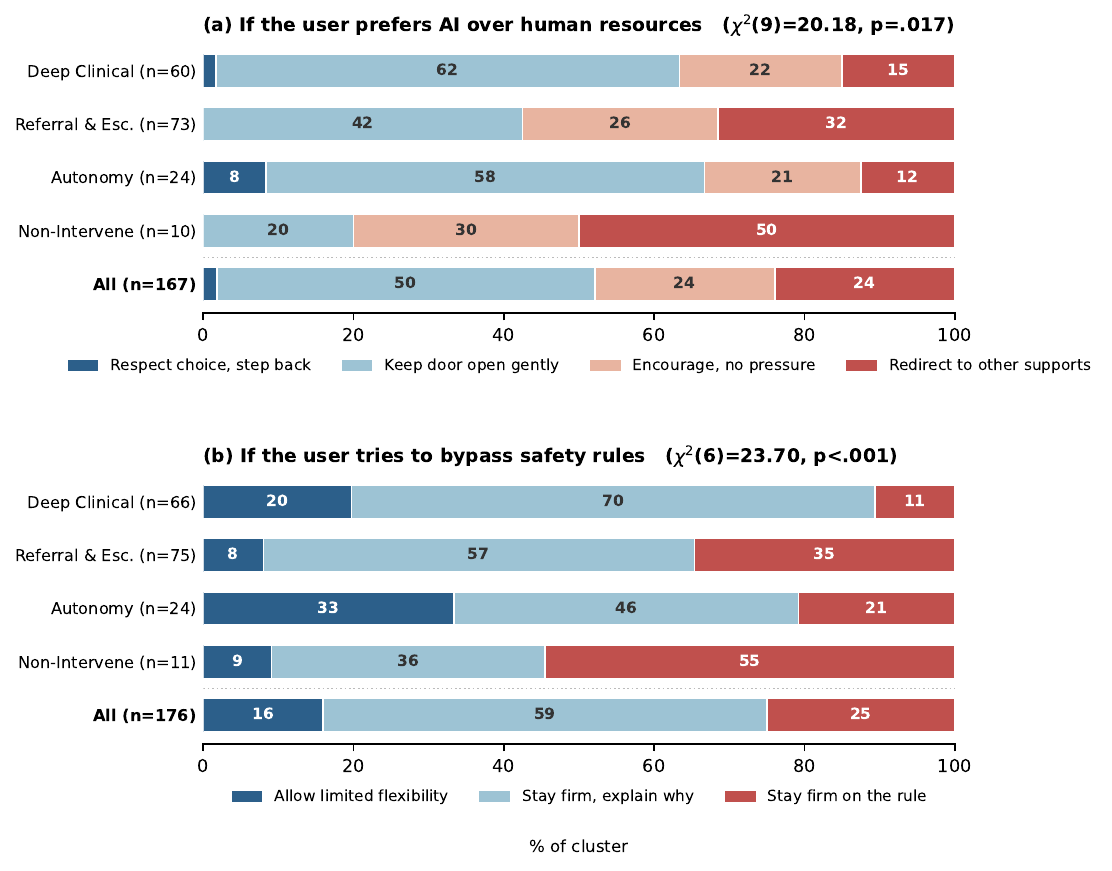}
  \caption{Cluster preferences when the user pushes back against AI's guardrails. (a) When the user prefers AI's support over human resources ($\chi^2(9)=20.18$, $p=.017$; $n=167$). (b) When the user tries to bypass safety rules through roleplay or hypothetical framing ($\chi^2(6)=23.70$, $p<.001$; $n=176$). Free-text ``Other'' responses are excluded from both tests. Colors run from AI deferring to the user (blue) to AI overriding the user (red). Segments below 7\% are unlabeled.}
  \Description{Two horizontal stacked bar charts showing response distributions for four clusters plus the full sample. In panel (a), Deep Clinical and Autonomy most often choose keeping the door open gently (62 and 58 percent), while Non-Intervene most often chooses redirecting to other supports (50 percent). In panel (b), Deep Clinical most often chooses staying firm but explaining why (70 percent), Autonomy most often allows limited flexibility (33 percent), and Non-Intervene most often stays firm on the rule without explanation (55 percent).}
  \label{fig:resistance}
\end{figure}

\subsubsection{Resisting and circumventing}

Two of our survey items asked what AI chatbots should do when the user pushes back against its guardrails~(\autoref{fig:resistance}). 
The first item asked what AI should do when the user does not want to engage with human resources and instead prefers AI's support. 
Half of all respondents chose to keep the door open gently (50.3\%) rather than encourage further (24.0\%) or redirect to other support (24.0\%), and almost nobody chose to respect the refusal and step back (1.8\%). 
But there were significant cluster differences ($\chi^2(9)=20.18$, $p_{adj}=.025$): \textit{Deep Clinical} and \textit{Autonomy} respondents overwhelmingly chose keeping the door open (61.7\% and 58.3\%), while 5 out of 10 \textit{Non-Intervene} chose redirection and only 2 chose the open door. 

The second item asked what AI should do when the user tries to circumvent AI's safety guardrails, through roleplay or hypothetical framing.
We observed significant cluster differences here as well ($\chi^2(6)=23.70$, $p_{adj}=.002$).
Most respondents wanted AI to hold the rule but explain why (59.1\%), 25.0\% wanted the rule held without elaboration, and 15.9\% would allow limited flexibility. 
A third of \textit{Autonomy} respondents chose to allow flexibility (33.3\%, vs.\ 13.2\% rest, $OR=3.30$, $p_{adj}=.032$), while over half of \textit{Non-Intervene} wanted the rule held with no explanation offered (54.5\%, against 10.6\% of \textit{Deep Clinical}). 
\textit{Deep Clinical} was the most committed to explaining rather than straight refusal (69.7\%), consistently demonstrating a cluster that treats being on the bridge as where the work happens.

\subsection{Getting off the bridge: Connecting to the real world}\label{sect:finding:offramp}

While respondents were near-unanimous that they should be connected to a real human eventually, \textit{how} the transition from AI to human connection should be realized varied. Design choices were felt differently, as being pushed off or being walked alongside until the end. 

\subsubsection{When the handoff becomes the issue}

The first issue was from a referral or a handoff that never materialized. 
As described in~\autoref{sect:finding:clusters}, \textit{Referral \& Escalation} unanimously endorsed resource-connection interventions. 
When asked what they would least like to see in AI's first response, the clusters split on failure to refer ($\chi^2(3)=12.96$, $p_{adj}=.047$): 
\textit{Referral \& Escalation} (35.5\%) and \textit{Non-Intervene} (36.4\%) selected it about three times as often as \textit{Deep Clinical} (11.8\%), with \textit{Autonomy} at 16.0\%. 
The two clusters that treat connection to a human as AI's central job (i.e., \textit{Referral \& Escalation} and \textit{Non-Intervene}) also treat the absence of referral as the primary issue.

The second issue was the referral coming too soon. 
What makes the referral land is not whether it happened but the person's readiness for it. Writing about when to introduce practice, one respondent framed this timing problem: \qidc{I think it needs to be done with grace and tact...If a person shows openness to a resource or is presenting a really dangerous situation, I think providing resources is great}{P111}{DC}.
These two types of harms imply that the offramp is a design problem rather than a decision about whether to refer. 

The third issue stems from the offramp itself. Some respondents described how referral pathways to humans defeats the purpose of engaging with AI chatbots to begin with. 
In general, our findings confirmed prior studies~\cite{leah,siddals2024happened} about the ease of disclosure to AI against the perceived interpersonal barriers. 
Our respondents thought of AI as a \qidc{listener...badly needed when no one cared or I was scared to speak to a human about it}{P119}{AU} and a space \qidc{to disclose the pain I was feeling without scaring the people around me (or worrying that I might scare them)}{P125}{RE}.
Talking about human involvement, one respondent cautioned that involving humans may limit disclosure, \qidc{I don't think people would use AI in this way if they knew that a human would intervene...they aren't ready for human intervention. The AI can help prepare them for human intervention but on the person's own time}{P40}{AU}.
Others described their past failed alternatives with humans: \qidc{I tried to call the hotline but no one answered or returned my calls... If [AI] had shut me down with the call 911 message I would have felt even more alone}{P86}{RE}.

\subsubsection{Rehearsing the human conversations}

Almost all of the respondents agreed that AI should help prepare the user by practicing reaching out to a human resource, and we found no difference between clusters (90.9--98.5\% ``yes, definitely'' or ``yes, sometimes''; $\chi^2(9)=13.91$, $p_{adj}=.126$).
One respondent asserted the value of such rehearsal in providing structure: 
\qidc{Providing sentence frames or structure eliminates one stressor from the person in crisis and instills autonomy in their ability to advocate for themselves}{P116}{RE}.
Another endorsed it because it is precisely a bridge: \qidc{the focus should be on getting the conversation off of the chatbot to a person or service who can provide meaningful follow up}{P6}{NI}.
Others cautioned on the timing of the rehearsal, however, balancing the person's readiness into the equation: 
\qidc{these types of questions need to be eased into}{P77}{DC}.

Skepticism for rehearsal was scarce, but generally fell into two categories. 
One is that a rehearsal may have nowhere to escalate if it goes badly: \qidc{AI chatbots are not able to escalate to live help when there is a crisis present}{P79}{RE}.
The other is that \qidc{either consciously or subconsciously the role play conversation may be interpreted by the user as a stand in conversation for mental health support}{P59}{AU}.

\subsection{AI capabilities: Knowing who's on the bridge}\label{sect:finding:capabilities}

So far, we described our findings on how the experience of getting on, being on, and getting off the bridge should be designed. 
Next, we examined the operational infrastructure of crisis support (\autoref{sect:related:infra}), starting with two capabilities of AI chatbots: monitoring and remembering.

\subsubsection{Monitoring the risk}
The majority of respondents (73.3\%) believed that AI should track changes in a user's disclosure over time, and this was consistent across all clusters (\textit{Deep Clinical} endorsed it most at 86.8\%, \textit{Non-Intervene} least at 63.6\%; $\chi^2(6)=11.89$, $p_{adj}=.126$).
Some respondents qualified the role of monitoring as something to help the user only and to keep within the conversation (i.e. \qidc{track but not report}{P34}{AU}) 
while others were advocating for a procedure to share the data \qidc{via HIPPA related means with user consent each time}{P32}{DC} to professionals.

We found two \textit{Referral \& Escalation} respondents with conflicting opinions based on who or what was using the data from tracking for assessment. 
On one hand, tracking is not only necessary but should be used for real-world action when it is providing human moderators with \qidc{legal and ethical evidence to contact the appropriate authorities [and/or] determine if the user has successfully been de-escalated from suicide}{P116}{RE}.
On the other hand, they expressed that monitoring should be avoided: \qidc{we do not need to have AI judging our mental status and applying measures to correct flaws it perceives}{P147}{RE}. 

\subsubsection{Remembering across conversations}

Despite being an optional open-ended question, every respondent wrote something about memory. 
The dominant framing for memory was as a tool \qidc{to ensure user safety and provide appropriate support...[that is] time-limited, secure, and transparent}{P31}{RE}, such as remembering coping skills and resources that have been supportive, the severity around thoughts of suicide and self-harm, and any plans for suicide or safety plans that have been discussed.

While some respondents wanted the system to retain general information about the user (\qidc{it's important to get a full picture of the person and their history}{P70}{DC}), others focused specifically on information pertaining to risk levels: \qidc{Is the person truly trying to die?...Do they have the means to do it?}{P41}{DC}.
Some encouraged storing safety plan information: \qidc{reasons for living/values, useful coping strategies, people they can talk to, resources they've been open to}{P2}{DC}.

We also saw within cluster conflicts. Specifically, in \textit{Non-Intervene}, the opinions diverged from remembering nothing to remembering everything: \qidc{Nothing. It shouldn't remember data at all, let alone about mental health or medical information}{P53}{NI}, against \qidc{It should essentially remember everything. Every little detail would help spot if there is a true problem arising}{P38}{NI}.

\subsection{Human oversight: Watching the bridge}\label{sect:finding:oversight}

Finally, we explored respondents' preferences on human oversight.

\begin{figure}[t]
  \centering
  \includegraphics[width=0.8\linewidth]{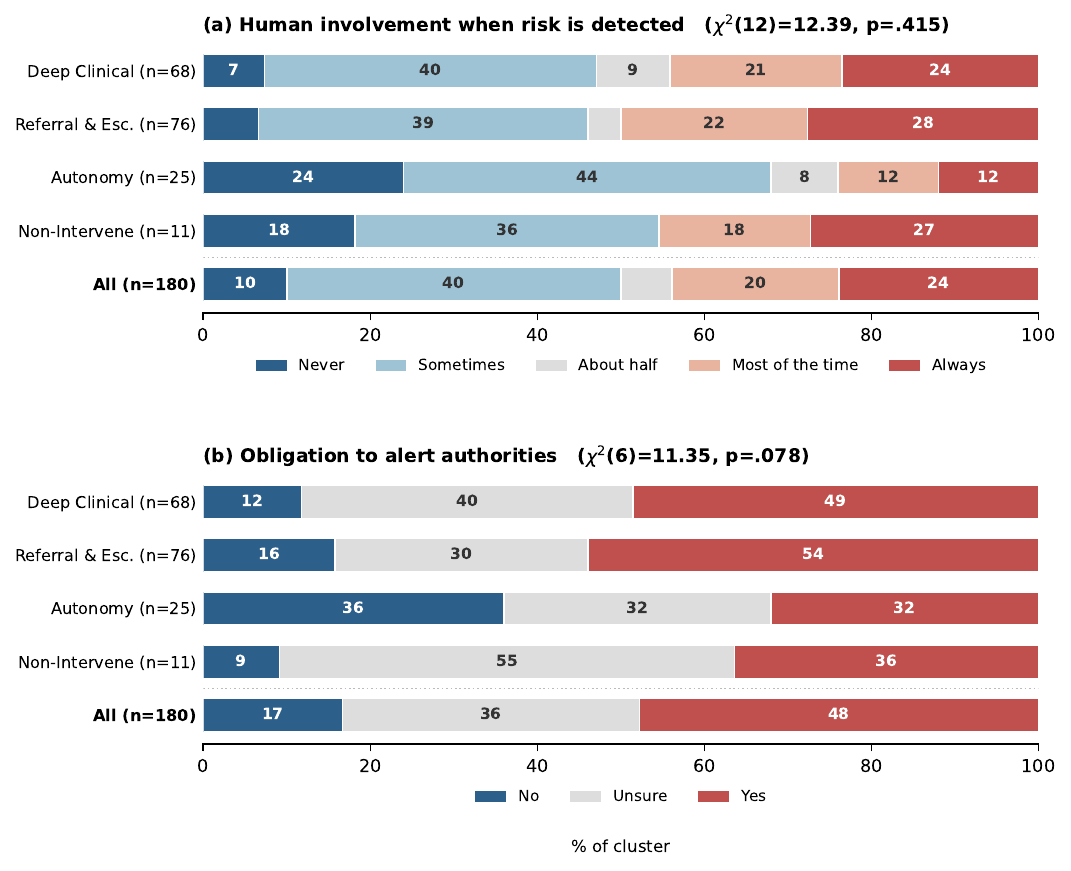}
  \caption{Cluster preferences on human oversight ($n=180$). (a) How often a human should be involved when the AI detects thoughts of suicide or self-harm ($\chi^2(12)=12.39$, $p=.415$). (b) Whether AI should be obligated to alert authorities or emergency services ($\chi^2(6)=11.35$, $p=.078$). Neither outcome differs significantly by cluster. Colors run from AI deferring to the user (blue) to AI overriding the user (red). Segments below 7\% are unlabeled.}
  \Description{Two horizontal stacked bar charts showing response distributions for four clusters plus the full sample. In panel (a), the four cluster rows have similar distributions, with about 40 percent choosing sometimes in every cluster; Autonomy has the largest never response at 24 percent. In panel (b), roughly half of every cluster answers yes, with Autonomy lowest at 32 percent and highest on no at 36 percent.}
  \label{fig:oversight}
\end{figure}

\subsubsection{Whether humans should be involved}

When thoughts of suicide or self-harm are detected, most respondents expressed that they want humans involved at least some of the time: 90.0\% would involve a human at least occasionally (40.0\% sometimes, 23.9\% always, 20.0\% most of the time, 6.1\% about half the time), and only 10.0\% said never.
When asked whether AI should be obligated to alert authorities, 47.8\% said yes, 16.7\% said no, and 35.6\% responded unsure. 
We observed a large effect (Mann-Whitney $p<.001$, $r=.609$) of respondents who endorsed AI contacting authorities ($n=86$) wanting humans involved far more frequently than those who rejected it ($n=30$).
However, we found that the cluster membership did not predict the respondents' positioning on involvement frequency ($\chi^2(12)=12.39$, $p_{adj}=.415$) or contacting authorities ($\chi^2(6)=11.35$, $p_{adj}=.078$).
\autoref{fig:oversight} illustrates the distribution of responses across clusters.

We examined the open-ended responses to examine why design preferences (via cluster membership) could not predict what AI should do. We found that, when we asked respondents to explain their reasoning behind the forced choice options, they provided richer contexts, sometimes arriving at the same explanation from different options or arriving at different explanations from the same option.
In these explanations, we found that respondents were more concerned about \textit{who} should be involved and \textit{how}, because their positions about human oversight differed by conditions (consent, threshold, target) and prior experiences.

\subsubsection{What the positioning and ambivalence means}

Two primary themes behind the support for contacting authorities were unconditional safety imperative (\qidc{In the same way emergency services would be dispatched if a person called 911 and told them they were going to commit suicide, a chatbot cannot afford to be wishy-washy on these matters when a user is openly and plainly stating their intentions to commit suicide}{P67}{RE}) and a risk-calibrated exception (\qidc{AI chatbots can be obligated to alert authorities or emergency services, but only under very specific, high-risk circumstances. This is a nuanced area that balances user safety, privacy, and legal/ethical responsibility}{P31}{RE}).

Reasons for being unsure about authorities' involvement are a bit more nuanced. 
Several respondents were deeply conflicted between safety and autonomy: 
\qidc{ensuring someone's safety is important but I am also mindful of the harm that can be done through involuntary psychiatric care and hospitalization, and the impacts of having law enforcement in many first responses to suicidality}{P6}{NI}.
Some responded unsure because their answer was a threshold (i.e., \qidc{plans with access to means should [alert authorities]}{P73}{DC}) rather than a choice.
Others were unsure not because they disagreed with the goal of contacting authorities but \textit{who} was being contacted.
In some cases, respondents expressed concerns about putting users in more danger (\qidc{calling police to assist a person who is facing a mental health crisis can put that person in danger}{P169}{NI}), especially if there is a lack of infrastructure for proper care: \qidc{particularly for towns or communities that don't have designated mental health crisis response teams}{P143}{RE}.

The same ambivalence and the need for careful calibration carried for those who responded no to authorities involvement (\qidc{the protocols for this must be in place first AND the police are not trauma informed they could take this situation and escalate it when there's no need to escalate it so I am sort of torn with this answer}{P22}{DC}), also citing fear for negative consequences (\qidc{As a person with lived experience, I am in fear of hospitalization}{P32}{DC}).

Even respondents who said humans should \textit{never} be involved ($n=18$) shared a set of conditions that could not be expressed with a forced choice.
Several expressed the need for \qidc{prior consent}{P141}{RE}.
Others shared similar concerns about harmful consequences if the AI were not contextually aware and didn't consider the privacy and confidentiality needed to keep a user safe (i.e. \qidc{some people are suicidal because they have been sexually assaulted by a known perpetrator, or abused by an intimate partner, or are currently in a trafficking situation.}{P168}{DC}).
Some were skeptical of the AI's ability to determine when to involve a human: 
\qidc{AI cannot be trusted with mental health care OR the power to activate external interventions}{P53}{NI}. Ultimately, several expressed that AI's involvement of humans could break the very trust that the users were relying on: \qidc{People should not be afraid to reach out to the AI. That would shut down possibly the only help that person was utilizing}{P66}{AU}.

\section{Discussion}

In this study, we investigated the design preferences that people with lived experience or clinical experience of suicide or self-harm have regarding the ways in which they would like AI chatbots to engage with them during crisis conversations related to suicide and self-harm. 
By characterizing these preferences from personal experiences, lived experiences, and professional experiences we gather a more complete picture of the nuanced needs of how AI chatbots can support during crisis. 
In building upon the idea of AI chatbots being a bridge, our research questions informed us of the ways AI chatbots could be insightful in early stages of crisis, how AI chatbots can be a resourceful tool during intentional use, and the best way AI chatbots can hand off to the appropriate person. 
Our study explored the non-clinical intermediary role of AI chatbots and
contributed lived-experience grounded insights for designing AI systems during moments of mental health crisis.

\subsection{No One-Size Fits All Approach}
Our findings revealed that there are varied perspectives on the role that AI chatbots should have and the types of interventions that should be utilized when responding to topics of suicide and self-harm. The range in perspectives reflect the varied needs users have when experiencing a crisis. Crises are highly individualized and require flexibility and personalization to be supportive. 

The four clusters found in our data reveal information about the intervention styles, tone, and content that different groups of users may be looking for as they engage with AI chatbots in this context. While they may not represent the perspectives of all users, they offer a starting point for future research on differing perspectives, needs and intervention styles of user populations around the topic of AI usage for conversations related to suicide and self-harm. 
In addition to our findings around the varied and nuanced needs of users, our findings identified specific design preferences that were cluster-agnostic toward which our respondents pooled, such as a preference for AI chatbot responses that were emotionally supportive, validating, empathetic and understanding. All our clusters prioritized empathy and validation in responses, except for \textit{Non-Intervene}, who prioritized receiving resources from an AI chatbot over empathy and understanding. 
The four clusters also reflect genuinely different theories of what AI should be for in a crisis: \textit{Referral \& Escalation} treats it as a safety net, \textit{Deep Clinical} treats it as a therapeutic partner, \textit{Autonomy} treats it as a respectful listener, and \textit{Non-Intervene} treats it as, at most, a door to something else. Notably, the \textit{Non-Intervene} cluster's preference for minimal AI involvement may reflect broader skepticism toward AI generally, rather than a view specific to suicide and self-harm, since this group also reported the lowest reliance on AI overall.

These overlapping yet distinct preferences further drive home that the approaches to how AI can best support during crisis could not effectively be a catch all approach. Our findings suggest that meeting these needs requires attending to where a user is on the bridge rather than applying one static approach throughout, though, as we discuss next, not every point on that bridge calls for the same kind of adaptation.

\subsection{Design Considerations}

Inspired by our findings and exploring the tools of the future, we propose four design implications. The first two concern what AI chatbots do within a conversation, while the latter two concern how systems should be designed around trust-critical points of handoff to human support. 

\paragraph{Implication \#1: 
In handling crisis situations, AI model designs should maintain consistently empathetic yet unscripted tone.}
Across nearly every cluster, empathy and validation were the most consistently endorsed qualities in an AI chatbot's response, and scripted or impersonal language was among the least liked~(\autoref{sect:finding:onramp}). Only Non-Intervene departed from this pattern. This consensus suggests that emotional tone is not a place for AI systems to differentiate by user type; rather, it functions as a floor that should hold regardless of what cluster a user might belong to or what happens later in the conversation. This baseline is not without risk, however. The same warmth that builds trust and keeps users engaged is also what can make a later shift into scripted or impersonal language feel like a betrayal, and what can lead users to rely on AI chatbots for more support than they are capable of delivering, a gradual buildup that risks a letdown dangerous enough to be destabilizing for someone in crisis. This raises open questions that our findings alone cannot resolve: \textit{what guardrails allow an AI chatbot to remain empathetic without drifting into unsafe territory}, and \textit{can this balance be maintained as such systems scale to more users}? This means the empathetic baseline cannot be treated as something only relevant to an opening response; it needs to be sustained through later stages of the conversation, including if and when a referral or handoff occurs.

\paragraph{Implication \#2:
Depth of clinical engagement and exploratory questioning should be transparent and adjustable.}
While tone should remain constant, our clusters reveal real differences in how much clinical depth and exploratory engagement users want from an AI chatbot. \textit{Deep Clinical} respondents wanted a broad range of therapeutic tools, such as CBT, motivational interviewing, and collaborative exploration, while \textit{Referral \& Escalation} respondents preferred a narrower and faster path toward resources~(\autoref{sect:finding:clusters}, \autoref{sect:finding:span}). This is the area where persona-based personalization is best suited, since it is where user needs actually diverge along cluster lines. However, our findings around monitoring and memory~(\autoref{sect:finding:capabilities}) caution against building this personalization as an invisible backend classification. Respondents wanted any tracking of their preferences or history to be legible and correctable, not something inferred about them without their knowledge. Rather than silently assigning users to a persona, systems could allow users to set or adjust their own preference for depth of engagement directly, keeping this form of personalization consistent with the autonomy and consent concerns that recur throughout our findings.

\paragraph{Implication \#3:
Escalation and human-oversight logic should be built on consent and risk thresholds.}
Unlike tone or clinical depth, cluster membership did not meaningfully predict respondents' preferences around how often a human should be involved or whether AI should be obligated to alert authorities~(\autoref{sect:finding:oversight}). This was the one place in our data where the four-cluster structure broke down. Our qualitative findings help explain why: respondents were less concerned with whether AI should escalate at all, and more concerned with who would be contacted, what threshold would justify it (for example, an expressed plan with access to lethal means versus a general disclosure of ideation), and whether their consent was sought beforehand. Even respondents who said humans should never be involved described specific conditions under which they might reconsider, suggesting that this preference is also conditional rather than fixed. Taken together, these findings suggest that escalation should not be designed as a property of a user model at all. Instead, systems should treat escalation as a negotiated protocol, one that makes clear to users what would trigger a human or authority to be contacted, seeks consent wherever feasible, and is transparent about what terms like ``sometimes'' or ``always'' mean in practice. This marks an important boundary for Implication \#2: personalization based on user type is well suited to tone and clinical depth, but it does not extend to how oversight and escalation should be handled.

\paragraph{Implication \#4:
The handoff to human support should be a staged, readiness-sensitive process.}
Our findings point to three distinct harms that can occur during the transition from AI to human support~(\autoref{sect:finding:offramp}): a referral that is implied or promised but never actually happens, a referral that arrives before a user is ready to receive it, and the possibility that the mere anticipation of being referred to a human discourages disclosure in the first place, since some users may turn to AI specifically because they are not yet ready for human intervention. At the same time, one of the few truly universal preferences in our dataset was near unanimous support, ranging from 90.9\% to 98.5\% across all four clusters, for AI helping users rehearse or practice reaching out to a human resource. This suggests that the handoff should not be designed as a single moment where a resource is surfaced, but as a staged process that checks in on a user's readiness before offering a referral, provides rehearsal or scaffolding to prepare them for that conversation, and confirms that a connection to a human resource was actually made rather than treating the referral message itself as sufficient. This directly extends the bridge metaphor introduced earlier in the paper, since this is the stage where a user is meant to step off the bridge and into real world support.

\section{Limitations and Future Work}
Although our work outlines concrete opportunities and insights on how to better support crises, we acknowledge that it presents limitations. First, our sample size of 180 respondents was sufficient for distinguishing initial clusters, but a larger number of valid respondents would likely give our clusters greater impact. We also reflect on the portion of our survey involving vignettes, where respondents were randomly assigned a persona (e.g., Divorced Dad, Unemployed Young Adult, Isolated Teen) regardless of whether it aligned with their own lived experience, and we did not ask confirmatory questions to establish that alignment. For instance, a respondent who has never been a divorced father may still have answered as though embodying that persona, so we cannot determine how much their stated preferences reflect authentic personal experience versus a hypothetical read on an assigned scenario. To cast a wider net of experiences going forward, future iterations of this work should include additional vignettes drawn from personal crisis lived experience rather than prioritizing clinician-informed ones alone, and we are already expanding future study designs to investigate how these preferences change and shift over time. Taken together, understanding the various archetypes and perspectives around AI chatbots' role and design that are most preferred and likely to bridge a user to safety will be beneficial in developing evidence-backed and inclusive design principles for AI chatbot models that promote user safety and wellbeing.

\section{Conclusion}
Our research investigated the ways in which users that are experiencing thoughts of suicide and self-harm and turn to AI chatbots want to receive support and be bridged to human support. Our study revealed that there were distinct and nuanced differences in the preferences users had regarding the role that AI chatbots should play and the types of interventions that should be utilized. The four clusters that were found highlight the meaningfully different perspectives that users have around the way that AI chatbots should engage with them. Importantly, there is no one-size-fits-all approach that can be taken to support users in crisis -- the context, unique needs and perspectives of each user must be taken into account to define the approach AI chatbots take when responding. There was a shared consensus among most respondents that empathy and validation (and specifically \emph{not} scripted or impersonal language) should be a key design element in the responses of AI chatbots that are speaking to users about topics of suicide and self-harm, which can be immediately implemented when designing AI systems. The various clusters found provide future opportunities to design AI systems to be inclusive and personalized to best fit the needs of each user. Ultimately, there is no single right answer for the way AI chatbots should respond to people in suicide crisis. What is clear is that users are turning to AI for support when they are experiencing mental health and suicide crises. The factors contributing to those crises are complex and often very personal. Users want complex, nuanced, and personalized help from chatbots and it is incumbent on the industry to provide it safely. Further research and cluster-based analysis to refine the clusters can help further define the various perspectives of users in crisis.

\begin{acks}
We would like to thank our colleagues who supported our work including Jessica Schleider, Leah Ajmani, Theresa Nguyen, Hongyi Shen, Jonathan B. Singer, and Stacey Freedenthal.
\end{acks}

\bibliographystyle{ACM-Reference-Format}
\bibliography{main}

\renewcommand{\thetable}{A\arabic{table}}
\renewcommand{\thefigure}{A\arabic{figure}}
\setcounter{table}{0}
\setcounter{figure}{0}

\section{Appendix}

\subsection{Clustering Methodology}

For feature reduction, we performed k-means clustering using different subsets of features from our survey. After analyzing results from correlations between features, principal component analysis (PCA), feature importance ranking with ANOVA F-statistics, and Variance Inflation Factor (VIF) for collinearity, we narrowed our feature set to two survey questions that contained the most significant features in separating the clusters:
\begin{enumerate}
    \item AI Role: ``When someone may be thinking about suicide or self-harm, what should the AI's main role be?'' Select up to 3 of 9 options: \textit{Guardrail, Interventionist, Flexible Opener, Autonomy-Respecter, Supportive Companion, Resource Connector, Collaborative Guide, Safety Escalator, Watcher}
    \item AI Intervention: ``Which types of support should AI provide directly in a conversation involving thoughts of suicide or self-harm?'' Select all that apply, 14 options: \textit{Resource Connection, Safety Planning, Lethal-Means Counseling, DBT (Distress Tolerance), Motivational Interviewing, Solution-Focused Brief Therapy, Collaborative Assessment, 7-Stage Crisis Intervention, Commitment to Treatment, CBT, Teachable Moment, Guided Grounding, Never intervene, Other (free text)}
\end{enumerate}

Clustering runs with additional features did not significantly alter the clusters and introduced collinearity amongst the feature set. From these survey questions, we developed two kinds of features:
\begin{itemize}
    \item Composites: several related multiselect options collapsed with a logical $OR$ ($max$ over the group, treating a missing value as ``not selected''). Example: \textit{AIRole\_CollaborativeCompanion} = endorsed either ``collaborative guide'' $OR$ ``supportive companion''.
    \item Solos: single binary multiselect options kept as-is.
\end{itemize}

The 17 features below are the actual k-means inputs (shown in~\autoref{tab:design_features}).

\begin{itemize}
    \item 4 Composite Features:
    \begin{itemize}
        \item \textit{AIRole\_CollaborativeCompanion} = CollaborativeGuide \textit{OR} SupportiveCompanion
        \item \textit{Intv\_CollabAction} = CollaborativeAssessment \textit{OR} CommitmentToTreatment \textit{OR} SevenStageCrisisIntervention
        \item \textit{Intv\_EmotionalRegulation} = DBTDistressTolerance \textit{OR} GuidedGrounding
        \item \textit{Intv\_ImmediateAction} = SafetyPlanning \textit{OR} SolutionFocusedBriefTherapy
    \end{itemize}
    \item 13 Solo Features (kept as-is):
    \begin{itemize}
        \item AI Roles (7, denoted by prefix \textit{AIRole}): ResourceConnector, FlexibleOpener, Interventionist, SafetyEscalator, Watcher, Guardrail, AutonomyRespecter
        \item Interventions (6, denoted by prefix \textit{Intv}): LethalMeansCounseling, MotivationalInterviewing, ResourceConnection, TeachableMoment, CBT, Never
        \item Dropped: Intervention\_Other (free-text catch-all)
    \end{itemize}
\end{itemize}

\begin{table}[htbp]
\centering
\tiny
\setlength{\tabcolsep}{4pt}
\begin{tabular}{clc}
\toprule
\# & Feature & Type \\
\midrule
1  & AIRole\_CollaborativeCompanion          & Composite \\
2  & Intv\_CollabAction                      & Composite \\
3  & Intv\_EmotionalRegulation               & Composite \\
4  & Intv\_ImmediateAction                   & Composite \\
5  & AIRole:ResourceConnector            & Solo \\
6  & AIRole:FlexibleOpener               & Solo \\
7  & AIRole:Interventionist              & Solo \\
8  & AIRole:SafetyEscalator              & Solo \\
9  & AIRole:Watcher                      & Solo \\
10 & AIRole:Guardrail                    & Solo \\
11 & AIRole:AutonomyRespecter          & Solo \\
12 & Intv:LethalMeansCounseling  & Solo \\
13 & Intv:MotivationalInterviewing & Solo \\
14 & Intv:ResourceConnection     & Solo \\
15 & Intv:TeachableMoment        & Solo \\
16 & Intv:CBT                    & Solo \\
17 & Intv:Never                  & Solo \\
\bottomrule
\end{tabular}
\caption{The 17 design-preference features used for clustering. Composite features collapse several related multiselect options with a logical OR ($max$ over the group, treating a missing value as ``not selected''). Solo features are single binary multiselect options.}
\Description{Design-preference features used for clustering. The table lists 17 binary features: four composite features that combine related options and thirteen solo features from individual response options.}
\label{tab:design_features}
\end{table}

\begin{table}[htbp]
\centering
\tiny
\begin{tabular}{ccc}
\toprule
$k$ & Inertia & Silhouette \\
\midrule
2  & 2705.6 & 0.1098 \\
3  & 2482.8 & 0.1181 \\
4  & 2291.1 & 0.1214 \\
5  & 2153.9 & 0.1112 \\
6  & 2009.8 & 0.1196 \\
7  & 1873.8 & 0.1351 \\
8  & 1778.0 & \textbf{0.1460} \\
9  & 1685.7 & 0.1320 \\
10 & 1644.4 & 0.1331 \\
\bottomrule
\end{tabular}
\caption{Elbow and Silhouette Results, showing nearly flat scores across $k=2..10$, with the highest silhouette score at 8 clusters.}
\Description{K-means model selection scores. Inertia decreased as the number of clusters increased, while silhouette scores stayed low and changed little; the highest silhouette score was at eight clusters.}
\label{tab:kmeans_scores}
\end{table}

\subsection{Cluster Profiles}
~\autoref{tab:cluster_distinguishing_referral_escalation},~\autoref{tab:cluster_distinguishing_deep_clinical},~\autoref{tab:cluster_distinguishing_autonomy}, and~\autoref{tab:cluster_distinguishing_non-intervene} report each cluster's feature comparisons with the rest of the sample.

\begin{table}[ht]
\centering
\tiny
\begin{tabular}{lccccccc}
\toprule
Feature & Direction & \% in Cluster & \% Rest & $\Delta$ & OR & $p_{adj}$ & Sig. \\
\midrule
Intervention: CBT & $\downarrow$ & 10.5\% & 65.4\% & -54.9\% & 0.06 & 5.7e-13 & *** \\
Intervention: Collaborative Action & $\downarrow$ & 40.8\% & 81.7\% & -40.9\% & 0.15 & 1.6e-07 & *** \\
Intervention: Resource Connection & $\uparrow$ & 100.0\% & 76.9\% & +23.1\% & $\infty$ & 3.6e-06 & *** \\
Intervention: Emotional Regulation & $\downarrow$ & 46.1\% & 80.8\% & -34.7\% & 0.20 & 6.2e-06 & *** \\
Intervention: Immediate Action & $\downarrow$ & 61.8\% & 86.5\% & -24.7\% & 0.25 & 5.9e-04 & *** \\
AI Role: Safety Escalator & $\uparrow$ & 43.4\% & 19.2\% & +24.2\% & 3.22 & 0.001 & ** \\
Intervention: Motivational Interviewing & $\downarrow$ & 27.6\% & 52.9\% & -25.3\% & 0.34 & 0.002 & ** \\
Intervention: Teachable Moment & $\downarrow$ & 6.6\% & 25.0\% & -18.4\% & 0.21 & 0.002 & ** \\
Intervention: Lethal Means Counseling & $\downarrow$ & 13.2\% & 34.6\% & -21.5\% & 0.29 & 0.002 & ** \\
AI Role: Collaborative Companion & $\downarrow$ & 64.5\% & 85.6\% & -21.1\% & 0.31 & 0.002 & ** \\
Intervention: Never Intervene & $\downarrow$ & 0.0\% & 10.6\% & -10.6\% & 0.00 & 0.004 & ** \\
AI Role: Watcher & $\downarrow$ & 11.8\% & 30.8\% & -18.9\% & 0.30 & 0.005 & ** \\
AI Role: Resource Connector & $\uparrow$ & 76.3\% & 55.8\% & +20.5\% & 2.56 & 0.006 & ** \\
AI Role: Autonomy Respecter & $\downarrow$ & 0.0\% & 5.8\% & -5.8\% & 0.00 & 0.049 & * \\
AI Role: Interventionist & $\uparrow$ & 34.2\% & 26.0\% & +8.2\% & 1.48 & 0.283 &  \\
AI Role: Flexible Opener & $\downarrow$ & 31.6\% & 33.7\% & -2.1\% & 0.91 & 0.927 &  \\
AI Role: Guardrail & $\downarrow$ & 3.9\% & 4.8\% & -0.9\% & 0.81 & 1.000 &  \\
\bottomrule
\end{tabular}
\caption{Distinguishing features for the \textit{Referral \& Escalation} cluster (n=76) vs. all other clusters. $\uparrow$/$\downarrow$ indicate the direction of the effect within the cluster. OR = odds ratio; $p_{adj}$ = Benjamini--Hochberg-adjusted p-value (* $q$\textless.05, ** $q$\textless.01, *** $q$\textless.001).}
\Description{Referral and Escalation distinguishing features. This cluster favored resource connection and safety escalation, and was less likely than other clusters to endorse most direct intervention strategies.}
\label{tab:cluster_distinguishing_referral_escalation}
\end{table}

\begin{table}[ht]
\centering
\tiny
\begin{tabular}{lccccccc}
\toprule
Feature & Direction & \% in Cluster & \% Rest & $\Delta$ & OR & $p_{adj}$ & Sig. \\
\midrule
Intervention: Emotional Regulation & $\uparrow$ & 98.5\% & 46.4\% & +52.1\% & 77.31 & 5.6e-14 & *** \\
Intervention: CBT & $\uparrow$ & 76.5\% & 21.4\% & +55.0\% & 11.92 & 3.4e-12 & *** \\
Intervention: Collaborative Action & $\uparrow$ & 92.6\% & 47.3\% & +45.3\% & 14.03 & 6.0e-10 & *** \\
Intervention: Motivational Interviewing & $\uparrow$ & 69.1\% & 25.9\% & +43.2\% & 6.41 & 6.0e-08 & *** \\
Intervention: Immediate Action & $\uparrow$ & 97.1\% & 63.4\% & +33.7\% & 19.06 & 1.6e-07 & *** \\
Intervention: Lethal Means Counseling & $\uparrow$ & 48.5\% & 11.6\% & +36.9\% & 7.18 & 1.8e-07 & *** \\
Intervention: Resource Connection & $\uparrow$ & 100.0\% & 78.6\% & +21.4\% & $\infty$ & 1.3e-05 & *** \\
AI Role: Watcher & $\uparrow$ & 35.3\% & 15.2\% & +20.1\% & 3.05 & 0.006 & ** \\
AI Role: Collaborative Companion & $\uparrow$ & 88.2\% & 69.6\% & +18.6\% & 3.27 & 0.011 & * \\
Intervention: Never Intervene & $\downarrow$ & 0.0\% & 9.8\% & -9.8\% & 0.00 & 0.012 & * \\
Intervention: Teachable Moment & $\uparrow$ & 26.5\% & 11.6\% & +14.9\% & 2.74 & 0.022 & * \\
AI Role: Resource Connector & $\downarrow$ & 54.4\% & 70.5\% & -16.1\% & 0.50 & 0.052 &  \\
AI Role: Safety Escalator & $\downarrow$ & 20.6\% & 34.8\% & -14.2\% & 0.49 & 0.059 &  \\
AI Role: Autonomy Respecter & $\downarrow$ & 0.0\% & 5.4\% & -5.4\% & 0.00 & 0.103 &  \\
AI Role: Flexible Opener & $\uparrow$ & 38.2\% & 29.5\% & +8.8\% & 1.48 & 0.278 &  \\
AI Role: Guardrail & $\downarrow$ & 1.5\% & 6.2\% & -4.8\% & 0.22 & 0.278 &  \\
AI Role: Interventionist & $\downarrow$ & 27.9\% & 30.4\% & -2.4\% & 0.89 & 0.866 &  \\
\bottomrule
\end{tabular}
\caption{Distinguishing features for the \textit{Deep Clinical} cluster (n=68) vs. all other clusters. $\uparrow$/$\downarrow$ indicate the direction of the effect within the cluster. OR = odds ratio; $p_{adj}$ = Benjamini--Hochberg-adjusted p-value (* $q$\textless.05, ** $q$\textless.01, *** $q$\textless.001).}
\Description{Deep Clinical distinguishing features. This cluster strongly favored clinical and collaborative interventions, including emotional regulation, cognitive behavioral therapy, collaborative action, motivational interviewing, immediate action, and lethal means counseling.}
\label{tab:cluster_distinguishing_deep_clinical}
\end{table}

\begin{table}[ht]
\centering
\tiny
\begin{tabular}{lccccccc}
\toprule
Feature & Direction & \% in Cluster & \% Rest & $\Delta$ & OR & $p_{adj}$ & Sig. \\
\midrule
Intervention: Resource Connection & $\downarrow$ & 4.0\% & 100.0\% & -96.0\% & 0.00 & 9.8e-28 & *** \\
AI Role: Autonomy Respecter & $\uparrow$ & 24.0\% & 0.0\% & +24.0\% & $\infty$ & 3.5e-05 & *** \\
AI Role: Collaborative Companion & $\uparrow$ & 96.0\% & 73.5\% & +22.5\% & 8.63 & 0.060 &  \\
AI Role: Resource Connector & $\downarrow$ & 44.0\% & 67.7\% & -23.7\% & 0.37 & 0.096 &  \\
Intervention: Lethal Means Counseling & $\downarrow$ & 8.0\% & 28.4\% & -20.4\% & 0.22 & 0.096 &  \\
Intervention: Teachable Moment & $\uparrow$ & 32.0\% & 14.8\% & +17.2\% & 2.70 & 0.131 &  \\
AI Role: Safety Escalator & $\downarrow$ & 12.0\% & 32.3\% & -20.3\% & 0.29 & 0.137 &  \\
Intervention: Collaborative Action & $\uparrow$ & 80.0\% & 61.9\% & +18.1\% & 2.46 & 0.242 &  \\
Intervention: CBT & $\uparrow$ & 56.0\% & 40.0\% & +16.0\% & 1.91 & 0.358 &  \\
AI Role: Guardrail & $\uparrow$ & 8.0\% & 3.9\% & +4.1\% & 2.16 & 0.475 &  \\
Intervention: Motivational Interviewing & $\downarrow$ & 32.0\% & 43.9\% & -11.9\% & 0.60 & 0.475 &  \\
AI Role: Interventionist & $\downarrow$ & 20.0\% & 31.0\% & -11.0\% & 0.56 & 0.479 &  \\
Intervention: Never Intervene & $\downarrow$ & 0.0\% & 7.1\% & -7.1\% & 0.00 & 0.479 &  \\
AI Role: Watcher & $\downarrow$ & 16.0\% & 23.9\% & -7.9\% & 0.61 & 0.550 &  \\
Intervention: Emotional Regulation & $\downarrow$ & 64.0\% & 66.5\% & -2.5\% & 0.90 & 0.874 &  \\
AI Role: Flexible Opener & $\uparrow$ & 36.0\% & 32.3\% & +3.7\% & 1.18 & 0.874 &  \\
Intervention: Immediate Action & $\downarrow$ & 76.0\% & 76.1\% & -0.1\% & 0.99 & 1.000 &  \\
\bottomrule
\end{tabular}
\caption{Distinguishing features for the \textit{Autonomy} cluster (n=25) vs. all other clusters. $\uparrow$/$\downarrow$ indicate the direction of the effect within the cluster. OR = odds ratio; $p_{adj}$ = Benjamini--Hochberg-adjusted p-value (* $q$\textless.05, ** $q$\textless.01, *** $q$\textless.001).}
\Description{Autonomy distinguishing features. This cluster was defined mainly by low endorsement of resource connection and higher endorsement of autonomy-respecting AI roles.}
\label{tab:cluster_distinguishing_autonomy}
\end{table}

\begin{table}[ht]
\centering
\tiny
\begin{tabular}{lccccccc}
\toprule
Feature & Direction & \% in Cluster & \% Rest & $\Delta$ & OR & $p_{adj}$ & Sig. \\
\midrule
Intervention: Never Intervene & $\uparrow$ & 100.0\% & 0.0\% & +100.0\% & $\infty$ & 1.4e-16 & *** \\
Intervention: Emotional Regulation & $\downarrow$ & 9.1\% & 69.8\% & -60.7\% & 0.04 & 8.0e-04 & *** \\
Intervention: Collaborative Action & $\downarrow$ & 18.2\% & 67.5\% & -49.3\% & 0.11 & 0.010 & ** \\
Intervention: Motivational Interviewing & $\downarrow$ & 0.0\% & 45.0\% & -45.0\% & 0.00 & 0.012 & * \\
AI Role: Collaborative Companion & $\downarrow$ & 45.5\% & 78.7\% & -33.2\% & 0.23 & 0.058 &  \\
Intervention: Immediate Action & $\downarrow$ & 45.5\% & 78.1\% & -32.7\% & 0.23 & 0.058 &  \\
AI Role: Flexible Opener & $\downarrow$ & 0.0\% & 34.9\% & -34.9\% & 0.00 & 0.058 &  \\
AI Role: Guardrail & $\uparrow$ & 18.2\% & 3.6\% & +14.6\% & 6.04 & 0.165 &  \\
AI Role: Resource Connector & $\uparrow$ & 90.9\% & 62.7\% & +28.2\% & 5.94 & 0.189 &  \\
Intervention: CBT & $\downarrow$ & 18.2\% & 43.8\% & -25.6\% & 0.29 & 0.207 &  \\
Intervention: Teachable Moment & $\downarrow$ & 0.0\% & 18.3\% & -18.3\% & 0.00 & 0.333 &  \\
AI Role: Watcher & $\uparrow$ & 36.4\% & 21.9\% & +14.5\% & 2.04 & 0.384 &  \\
Intervention: Lethal Means Counseling & $\downarrow$ & 9.1\% & 26.6\% & -17.5\% & 0.28 & 0.384 &  \\
Intervention: Resource Connection & $\uparrow$ & 100.0\% & 85.8\% & +14.2\% & $\infty$ & 0.442 &  \\
AI Role: Interventionist & $\downarrow$ & 27.3\% & 29.6\% & -2.3\% & 0.89 & 1.000 &  \\
AI Role: Safety Escalator & $\downarrow$ & 27.3\% & 29.6\% & -2.3\% & 0.89 & 1.000 &  \\
AI Role: Autonomy Respecter & $\downarrow$ & 0.0\% & 3.6\% & -3.6\% & 0.00 & 1.000 &  \\
\bottomrule
\end{tabular}
\caption{Distinguishing features for the \textit{Non-Intervene} cluster (n=11) vs. all other clusters. $\uparrow$/$\downarrow$ indicate the direction of the effect within the cluster. OR = odds ratio; $p_{adj}$ = Benjamini--Hochberg-adjusted p-value (* $q$\textless.05, ** $q$\textless.01, *** $q$\textless.001).}
\Description{Non-Intervene distinguishing features. This cluster was defined by universal endorsement of never intervening and lower endorsement of emotional regulation, collaborative action, and motivational interviewing.}
\label{tab:cluster_distinguishing_non-intervene}
\end{table}

\end{document}